\documentclass[11pt]{article}
\usepackage[a4paper,margin=0.8in]{geometry}
\usepackage{amsmath,amssymb,amsthm,microtype}
\usepackage{float}
\usepackage{booktabs,tabularx}
\usepackage[hidelinks]{hyperref}
\makeatletter
\def\begin@lgo{\begin{minipage}{1in}\begin{tabbing}
        \quad\=\qquad\=\qquad\=\qquad\=\qquad\=\qquad\=\qquad\=\qquad\=\qquad\=\qquad\=\qquad\=\qquad\=\qquad\=\kill}
\def\end@lgo{\end{tabbing}\end{minipage}}

\newenvironment{algorithm}
{\begin{tabular}{|l|}\hline\begin@lgo}
{\end@lgo\\\hline\end{tabular}}

\newenvironment{algo}
{\begin{center}\small\begin{algorithm}}
{\end{algorithm}\end{center}}
\def\Comment#1{\textsf{\textsl{$\langle\!\langle$#1\/$\rangle\!\rangle$}}}
\makeatother
\newtheorem{theorem}{Theorem}
\newtheorem{lemma}[theorem]{Lemma}
\newtheorem{corollary}[theorem]{Corollary}
\theoremstyle{definition}
\newtheorem{problem}{Problem}
\theoremstyle{remark}
\newtheorem*{remark}{Remark}
\title{Strongly polynomial combinatorial reductions for\\
weighted general factors and valuated jump system intersection}
\author{Shuai Shao\thanks{School of Computer Science and Technology,
University of Science and Technology of China, Hefei,~China.
\href{mailto:shao10@ustc.edu.cn}{\texttt{shao10@ustc.edu.cn}}}
\and Chao Xu\thanks{School of Computer Science and Engineering,
University of Electronic Science and Technology of China, Chengdu,~China.
\href{mailto:thechaoxu@gmail.com}{\texttt{thechaoxu@gmail.com}}}}
\hypersetup{
  pdftitle={Strongly polynomial combinatorial reductions for weighted general factors and valuated jump system intersection},
  pdfauthor={Shuai Shao and Chao Xu}
}
\date{}
\begin{document}
\maketitle
\begin{abstract}
We reduce the weighted general factor problem on $n$-vertex multigraphs
with real weights and integer capacities to $O(n^2)$ weighted $f$-factor
calls, giving a strongly polynomial combinatorial algorithm.
For a valuated jump system in dimension $n$ and a sponge, we reduce
optimization over their intersection to $O(n^2)$ parity optimization
problems on the same system, given feasible parities in the box hull
of the sponge.
\end{abstract}

\section{Introduction}

Let $G=(V,E)$ be an undirected multigraph with $n$ vertices, $m>0$ edges,
no isolated vertices, weights $w\in\mathbb R^E$ and capacities
$c\in\mathbb Z_{\ge0}^E$. A \emph{factor} is an integer vector
$0\le F\le c$ of weight $w(F)=w^\top F$. Its
degree vector $d_F$ sums the incident entries at each vertex, counting loops twice.
Each vertex has a nonempty list $B_v\subseteq\{0,\ldots,d_c(v)\}$ of
allowed degrees. The \emph{gap condition} requires successive entries in
increasing order to differ by at most two~\cite{Lovasz}.
Following Seb\H{o}~\cite{Sebo},
we call a product of nonempty finite integer lists satisfying the gap
condition a \emph{sponge}.
Write $B=\prod_{v\in V}B_v$. A $B$-factor is a factor $F$ with
$d_F\in B$.

\begin{problem}[Weighted general factor]\label{prob:factor}
Given $G,c,w$ and a sponge $B$ of allowed degrees, find a
maximum-weight $B$-factor or report that none exists.
\end{problem}

The \emph{interval} $[a,b]$ consists of all integers from $a$ to $b$.
A parity interval has the form $\{a,a+2,\ldots,b\}$ with
integers $a\le b$ and $a\equiv b\pmod 2$.
Write $[B_v]=[\min B_v,\max B_v]$ for the \emph{interval hull} of $B_v$
and $[B]=\prod_v[B_v]$ for the \emph{box hull} of $B$.

A capacitated weighted $f$-factor call solves Problem~\ref{prob:factor}
for singletons $B_v=\{f(v)\}$.
A factor problem is \emph{classical} if each list is an ordinary or a
parity interval~\cite{Sebo}.

The \emph{boundaries} of a list are the pairs $d,d+1$ it contains.
Splitting the sorted list at every boundary gives the partition
used by Dudycz and Paluch~\cite{DudyczPaluchWeighted}.
Kobayashi~\cite{Kobayashi} calls its parts \emph{maximal parity intervals}.
Each input list is given by these intervals in increasing order,
with one ordinary interval for each maximal run of singletons.
Each interval record gives its type and endpoints.
Let $t$ be the number of records.
We count exact arithmetic, comparisons and parity tests at unit cost.
Strong polynomiality bounds
the operation count by a polynomial in $n,m,t$ alone.

Cornu\'ejols~\cite{Cornuejols} solved the feasibility problem for unit
capacities. Cornu\'ejols's
1986 report~\cite{Cornuejols1986} left the weighted case open.
For the first case in Table~\ref{tab:comparison},
Szab\'o~\cite{Szabo} used Pap's result on restricted
$2$-matchings~\cite{Pap}.
For positive integer weights, Dudycz and Paluch~\cite{DudyczPaluch}
gave a pseudopolynomial algorithm and later achieved polynomial time
by weight scaling~\cite{DudyczPaluchWeighted}.

\begin{table}[H]
\centering\small
\setlength{\belowcaptionskip}{5pt}
\caption{Weighted general factors under the gap condition. The earlier rows use unit edge capacities.}
\label{tab:comparison}
\setlength{\tabcolsep}{5pt}
\begin{tabularx}{\linewidth}{@{}ll>{\raggedright\arraybackslash}Xl@{}}
\toprule
\textbf{Year} & \textbf{Source} & \textbf{Scope} & \textbf{Time complexity} \\
\midrule
2009 & Szab\'o~\cite{Szabo} & Rational weights, with the degrees skipped between each list's endpoints either all even or all odd & Polynomial \\
\addlinespace
2018 & Dudycz--Paluch~\cite{DudyczPaluch} & Positive integer weights & Pseudopolynomial \\
\addlinespace
2021 & Dudycz--Paluch~\cite{DudyczPaluchWeighted}, v3 & Positive integer weights & Polynomial \\
\addlinespace
2025 & Kobayashi~\cite{Kobayashi} & Integer weights & Polynomial \\
\addlinespace
2026 & Shao--\v{Z}ivn\'y~\cite{ShaoZivny} & Real weights, ordinary or parity intervals or lists of size at most three & Strongly polynomial \\
\midrule
--- & This paper & Real weights, integer capacities & Strongly polynomial \\
\bottomrule
\end{tabularx}
\end{table}

Kobayashi~\cite{Kobayashi} asked for a strongly polynomial algorithm
for weighted general factors.
Seb\H{o}~\cite{Sebo} showed how to minimize the $\ell_1$-distance
from $d_F$ to $B$ for unit capacities by solving the same problem
for parity intervals. Seb\H{o} asked whether a reduction to weighted
classical factors could prove polynomial solvability.
Our strongly polynomial reduction to weighted $f$-factors answers
both questions.

Following Kobayashi~\cite{Kobayashi}, let $J$ be the
set of attainable degree vectors and let $\varphi(x)$ be the maximum
weight of a factor with degree vector $x$. Problem~\ref{prob:factor}
asks us to maximize $\varphi$ on $J\cap B$.
The pair $(J,\varphi)$ is a valuated jump system as defined in
Section~\ref{sec:prelim}. For any such system, given the coordinate parities
of a point in $J\cap[B]$, we reduce maximization of $\varphi$ on $J\cap B$
to the case where each list is a parity interval.

\section{Preliminaries}\label{sec:prelim}

A step from $x$ toward $y$ is a signed unit vector decreasing their $\ell_1$
distance. A nonempty $J\subseteq\mathbb Z^n$ is a \emph{jump
system}~\cite{BouchetCunningham} if for any $x,y\in J$ and step $s$ from $x$
toward $y$, either $x+s\in J$ or $x+s+s'\in J$ for some step $s'$ from $x+s$
toward $y$.

Write $[x,y]$ for the smallest integer box containing $x$ and $y$.
For a jump system $J$ and $\varphi\colon J\to\mathbb R$, we call
$(J,\varphi)$ a \emph{valuated jump system} if the following condition
holds for every affine function $\lambda$ on $\mathbb R^n$. Whenever
$x,y\in J$ are the only two maximizers of $\varphi+\lambda$ on
$J\cap[x,y]$, we have $\|x-y\|_1\le 2$.
For $J\subseteq\{0,1\}^n$, this condition is the valuated
$\Delta$-matroid condition of Cheung et al.~\cite{CheungEtAl}, also
used by Chin~\cite{Chin}, for the cost $-\varphi$ extended by $+\infty$ off $J$.
Restricting $J$ to any box meeting $J$ preserves both axioms
since the box contains $[x,y]$ for any two retained points.

\begin{problem}[Valuated jump system intersection]\label{prob:jump}
Given a valuated jump system $(J,\varphi)$ and a sponge
$B$ with $t$ records, find a maximizer of
$\varphi$ on $J\cap B$ or report infeasibility.
\end{problem}

A \emph{parity product} is a product of parity intervals.
Kobayashi~\cite{Kobayashi} formulated valuated jump system
intersection for integer-valued objectives and used an oracle for
optimization over parity products.
For fixed $J,\varphi$, the \emph{parity optimization oracle}
\textsc{OptimizeParityProduct}$(P)$ takes a
parity product $P\subseteq[B]$ and returns a maximizer of
$\varphi$ on $J\cap P$
or reports infeasibility. We assume one comparison suffices to test
$\varphi(x)\ge\varphi(y)$ for returned points $x,y$.
The \emph{parity vector} of $x$ is $x\bmod 2$, taken coordinatewise.
Write $P(\tau)=\{z\in[B]:z\bmod 2=\tau\}$, a parity
product whenever it is nonempty.

For a sponge $S=\prod_i S_i$, number the maximal parity intervals
$I_{i,1},\ldots,I_{i,k_i}$ of each $S_i$ in increasing order.
For each valid index vector $a\in\prod_i[1,k_i]$, write $P_S(a)=\prod_i I_{i,a_i}$.
For $x\in P_S(a)$ and $y\in P_S(b)$, Kobayashi's distance~\cite{Kobayashi}
is $b_S(x,y)=\|a-b\|_1$.
The term $|a_i-b_i|$ counts the boundaries $d,d+1$ of $S_i$ separating
$x_i$ and $y_i$ ($\min\{x_i,y_i\}\le d<\max\{x_i,y_i\}$).
Call $x,y$ \emph{neighbors} in $S$ if $b_S(x,y)\le 2$.
In extending Dudycz and Paluch's local
search~\cite{DudyczPaluchWeighted} to jump systems,
Kobayashi~\cite{Kobayashi} partitions this neighborhood into
$O(n^2)$ parity products.

\section{Valuated jump system intersection}\label{sec:jump}

\begin{theorem}\label{thm:jump}
Given the parity vector $x\bmod 2$ for some $x\in J\cap[B]$, one can solve
Problem~\ref{prob:jump} with $O(n^2)$ calls to the parity optimization
oracle and $O(t+n^3)$ additional operations.
\end{theorem}

A maximizer $x$ on $J\cap[B]$ remains optimal on
$J\cap\prod_i(B_i\cup\{x_i\})$. We can therefore recover $B$
by deleting at most one entry per list. To find $x$ we release the
supplied parity constraints one at a time. If the optimum improves,
adding just the entry used by a new maximizer in that coordinate
suffices to attain the new value.

Shao and \v{Z}ivn\'y~\cite{ShaoZivny} showed that in their
setting (Table~\ref{tab:comparison}), one local search updates an
optimum after adding a degree immediately below or above a
two-element parity interval.
We show that one search suffices in either direction
for arbitrary sponges.

\begin{lemma}\label{lem:jump-deletion}
Let $(J,\varphi)$ be a valuated jump system, $S$ a sponge and
$d\in S_i$ for some $i$. Let $S'$ agree with $S$ except that
$S'_i=S_i\setminus\{d\}$. If $J\cap S'\ne\varnothing$, then every
maximizer of $\varphi$ on $J\cap S$ has a neighbor in $S$ that
maximizes $\varphi$ on $J\cap S'$, and conversely.
\end{lemma}
\begin{proof}
Induct on the total number of missing integers between the endpoints
of the lists of $S$. Let $x$ and $y$ maximize $\varphi$
on $J\cap S$ and $J\cap S'$, respectively. In the forward direction
fix $x$ and choose $y$ closest to $x$ in $\ell_1$. For the converse
fix $y$ and choose $x$ closest to $y$ in $\ell_1$. Let $r$ be the fixed
point. If $x=y$ we are done.
Otherwise $x_i=d$, since $x_i\ne d$ would make $r$ optimal on both sets.

Replace $S$ and $S'$ by their intersections with $[x,y]$.
This preserves all boundaries separating $x$ and $y$.
We add an affine function to $\varphi$ to make $x,y$ the only
maximizers on $J\cap S$.

The corner opposite $r$ is the unique point farthest from $r$
in $[x,y]$. By our closest choice, $y$ is therefore the unique
maximizer on $J\cap S'$ if $r=x$, and $x$ on $J\cap S$ if $r=y$.
To break ties in favor of $r$, take
$g(z)=\varphi(z)-\epsilon\|z-r\|_1$ for sufficiently small $\epsilon>0$.
Since the box is finite, $g$ has unique maximizers $x$ before deletion
and $y$ after. The penalty is affine on the box since $r$ is a corner.
To make the two values equal, add to $g$ the affine function of $z_i$ that is zero
at $x_i$ and $g(x)-g(y)>0$ at $y_i$. It vanishes on the deleted points
and is largest at $y_i$, so only $x,y$ maximize on $J\cap S$.
We use this perturbed valuation below.

If no integers are missing, $S=[x,y]$ and the valuation property gives
$b_S(x,y)=\|x-y\|_1\le 2$.

Otherwise insert a missing integer $q$ in list $j$, obtaining $S^+$.
By the gap condition, $q-1,q+1\in S_j$, so
inserting $q$ creates two boundaries.
The number of missing integers decreases and cannot increase
under restriction to a box. If no maximizer on $J\cap S^+$ uses $q$
in coordinate $j$, then $x,y$ are still the only maximizers.
Deleting $d$ from list $i$ leaves only $y$ optimal, so induction gives
$b_S(x,y)\le b_{S^+}(x,y)\le 2$.

Otherwise choose a maximizer $z$ on $J\cap S^+$ with $z_j=q$.
Since $z\in[x,y]$, each boundary separating $x,y$ in $S^+$ separates
exactly one of the pairs $x,z$ and $z,y$. Thus
$b_S(x,y)+2=b_{S^+}(x,z)+b_{S^+}(z,y)$.
For each $v\in\{x,y\}$, intersect $S^+$ with $[z,v]$. Deleting $q$ now leaves
$v$ as the unique maximizer since $q$ lies strictly between
$x_j$ and $y_j$ and hence this box excludes the other endpoint.
Induction gives $b_{S^+}(z,v)\le 2$ for each $v$, hence $b_S(x,y)\le 2$.
\end{proof}

In both updates the entry added or deleted forms a singleton
maximal parity interval. If the current point ceases to be optimal,
a boundary in the changed list separates it from the neighboring
optimum of Lemma~\ref{lem:jump-deletion}. At most one further boundary
separates them. Thus we need try only $O(n)$ parity vectors for an
insertion or $O(n)$ interval index vectors for a deletion.

In Algorithm~\ref{alg:jump}, we call \textsc{OptimizeBox}$(B,\sigma)$
with the supplied parity vector $\sigma$ and pass the resulting
maximizer $x$ on $J\cap[B]$ to \textsc{OptimizeSponge}$(B,x)$.
Both functions use the original $\varphi$, skip empty products,
ignore infeasible answers and break ties arbitrarily.
\begin{figure}[H]
\renewcommand{\figurename}{Algorithm}
\begin{algo}
\textbf{Shared input}\quad \textsc{OptimizeParityProduct} for $(J,\varphi)$ and comparisons of $\varphi$ on returned points.\\[.5ex]
\textsc{OptimizeBox}$(B,\sigma)$\qquad\Comment{Release the parity constraints}\\
\>$(x,\tau)\gets(\text{\textsc{OptimizeParityProduct}}(P(\sigma)),\sigma)$.\\
\>For $i=1,\ldots,n$\\
\>\>For each $\rho$ obtained from $\tau$ by flipping $i$ alone or $i$ and one $j<i$\\
\>\>\>Call \textsc{OptimizeParityProduct}$(P(\rho))$.\\
\>\>Let $C$ consist of $(x,\tau)$ and all pairs $(z,\rho)$ with $z$ returned for $P(\rho)$ in this iteration.\\
\>\>Choose $(x,\tau)\in\operatorname*{arg\,max}_{(z,\rho)\in C}\varphi(z)$.\\
\>Return $x$.\\[.5ex]
\textsc{OptimizeSponge}$(B,x)$\qquad\Comment{Restore the original lists}\\
\>$S_i\gets B_i\cup\{x_i\}$ for all $i$.\\
\>While $S\ne B$\\
\>\>Choose $i$ with $S_i\ne B_i$.\\
\>\>Let $a$ satisfy $x\in P_S(a)$.\\
\>\>For each valid $b$ with $\|b-a\|_1\le 2$ and $b_i\ne a_i$\\
\>\>\>Call \textsc{OptimizeParityProduct}$(P_S(b))$.\\
\>\>Let $C$ be the set of points returned in this iteration.\\
\>\>If $C=\varnothing$, report infeasibility and stop.\\
\>\>Choose $x\in\operatorname*{arg\,max}_{z\in C}\varphi(z)$.\\
\>\>$S_j\gets B_j$ for every $j$ with $x_j\in B_j$.\\
\>Return $x$.
\end{algo}
\caption{Valuated jump system intersection given a parity vector.}\label{alg:jump}
\end{figure}

\begin{proof}[Proof of Theorem~\ref{thm:jump}]
\textsc{OptimizeBox}.
At the start of iteration $i$, let $S'$ consist of the points of $[B]$ with parity $\sigma_j$
in each coordinate $j\ge i$.
We maintain that $x$ maximizes $\varphi$ on $J\cap S'$
and has parity vector $\tau$. The initial query on $P(\sigma)$
gives such a point. Every candidate satisfies the constraints
at $j>i$. Since $x$ is a candidate, it suffices to consider a strict
improvement.

Let $y$ attain the improved optimum. Adding just $y_i$ to $S'_i$ gives a
sponge $S$ since $S'_i$ contains every integer of parity $\sigma_i$
in $[B_i]$. The maximum on $J\cap S$ is $\varphi(y)$.
By Lemma~\ref{lem:jump-deletion} applied to the deletion
of $y_i$ from $S_i$, some optimum $z$ on $J\cap S$ is a
neighbor of $x$ in $S$.
We have $z_i=y_i$ since otherwise $z$ was already feasible.
Since $y_i$ alone has its parity in $S_i$, exactly one boundary
separates $x_i$ and $z_i$. Each further parity change requires another
boundary, so $z$ can also change parity in at most one coordinate $j<i$.
Thus we query its parity product without knowing $y_i$ and attain
$\varphi(y)$.

Choosing a maximizing pair preserves the invariant and requires
at most $i$ new queries.
After the last iteration $x$ is optimal on $J\cap[B]$.

\textsc{OptimizeSponge}.
We maintain $S_j=B_j\cup\{x_j\}$ for every $j$ and optimality
of $x$ on $J\cap S$. Initially this holds since $x\in S\subseteq[B]$
and $x$ is optimal on $J\cap[B]$. Restoring $B_i$ deletes just $x_i$.
By the gap condition, $x_i-1,x_i+1\in B_i$, so $I_{i,a_i}=\{x_i\}$.
Hence a point in $P_S(b)$ survives exactly when $b_i\ne a_i$.
By the distance formula, the queried products partition the surviving neighbors of $x$.
We change $a_i$ alone by $\pm1$ or $\pm2$, or change
$a_i$ and one other index by $\pm1$ independently.
There are at most $4+4(n-1)=4n$ such products.

By Lemma~\ref{lem:jump-deletion}, the best point returned is optimal
after the deletion. If no point is returned, the remaining product,
which contains $B$, is infeasible.
For the new maximizer $x$, restoring all lists with $x_j\in B_j$
preserves optimality since $x$ remains feasible. In every other list,
$x_j$ must be the unique extra entry. This reestablishes the invariant
and permanently restores at least list $i$.

At the start of \textsc{OptimizeSponge} one $O(t)$ scan locates
the interval containing each $x_i$ or the interval split
by inserting it. Each query in this function
specifies the intervals of its answer. Store the two sides of a
split interval with the temporary singleton until restoration.
Store each index as a record pointer and, within a run of
singletons, the entry itself. Restoring a list redirects pointers
from either side of the split to the original record.
This gives constant-time access to adjacent intervals.

After the initial query, each function in Algorithm~\ref{alg:jump}
has at most $n$ iterations, each with $O(n)$ queries and $O(n)$
additional work per query. Selecting a maximizer takes at most one
comparison per returned point, for $O(n^2)$ objective comparisons
and $O(t+n^3)$ additional operations in all.
\end{proof}

\begin{corollary}\label{thm:main}
There is a strongly polynomial combinatorial reduction of Problem~\ref{prob:factor}
to $O(n^2)$ capacitated weighted $f$-factor calls on multigraphs with $O(n)$
vertices and $O(m)$ edges. It uses $O(t+n^2m)$ additional operations.
In particular, a strongly polynomial combinatorial algorithm finds a
maximum-weight $B$-factor or reports infeasibility.
\end{corollary}
\begin{proof}
Let $J=\{d_F:F\text{ is a factor of }G\text{ with capacities }c\}$
and, for $x\in J$, let
$\varphi(x)=\max\{w(F):d_F=x\}$.
Apply Murota's exchange property~\cite{MurotaJump}
to the negated weights, treating $e$ as $c_e$ copies in the proof only.
Then $J$ is a jump system~\cite{BouchetCunningham}
and for distinct $x,y\in J$ there are
$x',y'\in J\cap[x,y]$ with $x'+y'=x+y$, $\|x'-x\|_1=\|y'-y\|_1=2$
and $\varphi(x')+\varphi(y')\ge\varphi(x)+\varphi(y)$.
Since $x'+y'=x+y$, adding any affine function $\lambda$ to
$\varphi$ preserves the inequality. If $x,y$ alone maximize
$\varphi+\lambda$ in the box, $x',y'$ must also maximize it. Thus $x'=y$, $y'=x$ and
$\|x-y\|_1=2$.

One $f$-factor call suffices to find an optimal $[B]$-factor $F$
or report infeasibility. Use the original instance if all
lists are singletons and Gabow's interval reduction~\cite{Gabow} otherwise.
The degree vector $d_F$ already maximizes $\varphi$ on
$J\cap[B]$, so we call \textsc{OptimizeSponge}$(B,d_F)$ directly.
To implement \textsc{OptimizeParityProduct}$(P)$ with lists $\{a_v,a_v+2,\ldots,b_v\}$,
take $f(v)=b_v$ and add a zero-weight loop of capacity
$(b_v-a_v)/2$ at $v$ to absorb the even slack~\cite{DudyczPaluchWeighted}.
The oracle reports infeasibility if the call fails and otherwise
returns the degree vector after removal of the added loops. For the initial call
and each successful query, retain the factor $F$ on $G$ and its weight
$w(F)=\varphi(d_F)$ for the output and comparisons.

Each call adds at most one vertex and $n+1$ edges.
Inside each call we discard zero-capacity edges.
If an isolated vertex has positive demand, we report infeasibility.
Otherwise we discard all isolated vertices and return the zero factor
if no edges remain. Subdivide each remaining edge $e$ twice to
obtain a simple graph $H$. Give both new vertices demand $c_e$ and all
three edges capacity $c_e$. For $h=1+|w_e|$, the positive weights
$h,2h-w_e,h$ and forced counts $k,c_e-k,k$ give the original
contribution $kw_e$ plus the constant $c_e(2h-w_e)$.
On $H$ we run Gabow's strongly polynomial combinatorial
algorithm~\cite{Gabow} and report infeasibility if a search fails or if
$|V(H)|+|E(H)|$ augmentations do not yield an $f$-factor.
Since $n\le 2m$, the $O(m)$ extra work per call gives
$O(t+n^2m)$ total overhead by Theorem~\ref{thm:jump}.
\end{proof}

\begin{remark}
Theorem~\ref{thm:jump} recovers Kobayashi's result on valuated
jump system intersection~\cite{Kobayashi} with the objective
comparisons used in the algorithm given there.
Kobayashi's feasible point supplies the
parity vector. Kobayashi's axiom (SBO-M-JUMP) implies the two-step exchange
inequality~\cite{Kobayashi} and hence the valuation property by the
argument in the proof of Corollary~\ref{thm:main}.
\end{remark}

\paragraph{AI disclosure.}
We used OpenAI's GPT-6.3~Astra to help discover and simplify the proof and edit the manuscript.

\bibliographystyle{abbrv}
{\small
\let\originalthebibliography\thebibliography
\renewcommand{\thebibliography}[1]{\originalthebibliography{#1}\setlength{\itemsep}{0pt}}
\bibliography{references}}

\end{document}